\documentclass[12pt,journal]{IEEEtran}

\usepackage{graphicx}
\usepackage{multirow}
\usepackage[colorlinks, linkcolor=blue,  anchorcolor=blue,
            citecolor=blue
            ]{hyperref}

\usepackage{amsmath}
\usepackage{amssymb}
\usepackage{amsthm}
\usepackage{mathrsfs}

\theoremstyle{plain}
\newtheorem{theorem}{Theorem}[section]
\newtheorem{lemma}[theorem]{Lemma}
\newtheorem{proposition}[theorem]{Proposition}
\newtheorem{corollary}[theorem]{Corollary}
\newtheorem{definition}[theorem]{Definition}
\newtheorem{example}[theorem]{Example}
\newtheorem{remark}[theorem]{Remark}

\newcommand{\F}{\mathbb{F}}
\newcommand{\Fq}{\mathbb{F}_q}
\newcommand{\Fqx}{\mathbb{F}_q(x)}
\newcommand{\Kum}{C_{\mathrm{Kum}}}
\newcommand{\Cbase}{C_{\mathrm{base}}}
\newcommand{\GRS}{\mathrm{GRS}}
\newcommand{\RS}{\mathrm{RS}}
\newcommand{\Tr}{\mathrm{Tr}}

\newcommand{\Div}{\mathrm{Div}}
\newcommand{\wt}{\mathrm{wt}}
\newcommand{\supp}{\mathrm{supp}}

\newcommand{\ord}{\operatorname{ord}}

\begin{document}
\onecolumn

\title{Optimal $(r,\delta)$-Locally Repairable Codes of Quadratic Length from Kummer Extensions}

\author{Liming~Ma, Yudi~Qi, and Yipeng~Wang}

\maketitle

\begin{abstract}
Locally repairable codes are widely deployed in large-scale distributed storage systems, and algebraic-geometry-based constructions of such codes have attracted considerable attention. In this paper we propose a framework that produces optimal $q$-ary $(r,\delta)$-locally repairable codes from Kummer curves $Y^{s}=G(X)$ with $s\mid (q-1)$ and $\deg G=e\le s/(r-1)$. We prove the upper bounds on the code length, and two explicit families of Kummer codes are given with lengths attain it, that is, of order $O(q^{2})$ for fixed $r$. We further reveal the matrix-product structure of our codes, and determined our advantage region compared with nested matrix=product construction. Finally, we prove that the degree condition $(r-1)e\le s$ is indispensable, and quantify the near-optimal codes obtained when it is dropped.
\end{abstract}


\section{Introduction}

With the rapid development of big data applications, distributed storage systems have been extensively deployed, where storage node failures are a common concern. Traditional erasure codes need to retrieve data from a large number of surviving nodes when reconstructing a single failed node, which makes them inadequate for modern distributed storage systems. To solve this problem, the \emph{locally repairable codes} (LRCs) were introduced.

In 2012, Gopalan \emph{et al.}~\cite{b1} derived the Singleton-type bound for locally repairable codes and introduced the concept of optimal LRCs, i.e., codes attaining this bound. In the same year, Prakash \emph{et al.}~\cite{b2} formally introduced the notion of $(r,\delta)$-locally repairable codes as a generalization of the earlier $r$-locally repairable codes, and further provided the generalized Singleton-type bound, which accounts for the simultaneous recovery of multiple failed nodes. These two works laid the theoretical foundation for subsequent research on locally repairable codes.

Since then, researchers have employed a variety of approaches to construct optimal locally repairable codes with desirable parameters, among which algebraic-geometric codes (AG codes) have played an important role. Since Goppa's pioneering work in the 1980s, AG codes have developed into a well-established approach in coding theory; its fundamental procedure comprises constructing an algebraic curve, selecting a set of places for evaluation, constructing the corresponding function space, and finally evaluating the functions at the selected places to generate the code.

\subsection{Some Known Results}

In 2014, I.~Tamo and A.~Barg~\cite{b4} used good polynomials to construct Reed--Solomon-like optimal $r$-LRCs, and the same construction was subsequently generalized to $(r,\delta)$-LRCs in~\cite{b5}. In~\cite{b6}, they systematically generalized the earlier constructions to arbitrary algebraic curves by selecting rational points on the curves as evaluation points and using polynomial interpolation for local repair. This work is among the earliest works to construct LRCs using AG codes.

In 2019, Li, Ma and Xing~\cite{b10} used completely split places of Galois covers induced by automorphism subgroups of elliptic curves, and thereby constructed optimal LRCs with lengths reaching $q+2\sqrt{q}$, where the locality $r$ takes several integer values, up to $23$. One year later, Jin, Ma and Xing~\cite{b9} applied the previous method to rational function fields, obtained a wide range of combinations of locality $r$ and length $n$ by selecting different automorphism subgroups, thereby covering parameters that were not attainable by the previous Tamo--Barg constructions.

Subsequently, in 2023, Ma and Xing~\cite{b11} incorporated translation automorphism subgroups into their analysis, characterized the group structure of the automorphism groups of elliptic curves, and obtained optimal LRCs with a much wider range of locality $r$ than those in~\cite{b10}.

More recently, Huang and Zhao~\cite{b12} applied the automorphism-based method to hyperelliptic curves of genus $2$, and constructed some LRCs whose locality $r$ satisfied $(r+1)\mid 240$ and whose length $n$ approached $q+4\sqrt{q}$.

Besides curves, AG-LRCs have also been generalized to surfaces. Early in 2017, Barg \emph{et al.}~\cite{b7} constructed several families of optimal LRCs via algebraic surfaces over finite fields. In 2021, Salgado \emph{et al.}~\cite{b13} constructed several optimal LRCs with locality $r=3$, based on $\mathbb{A}^{r-1}\times\mathbb{A}^{1}$ and $\mathbb{P}^{1}\times\mathbb{P}^{1}$, especially a code with length $n$ reaching $4q$.

There are also systematic approaches that do not rely on AG codes. For example, Luo, Ezerman and Ling~\cite{b14} proposed constructions of optimal $(r,\delta)$-LRCs based on matrix-product codes, yielding super-linear code lengths and minimum distances ranging from $\delta$ to values exceeding $2\delta$; Galindo \emph{et al.}~\cite{b15} constructed a large family of optimal $(r,\delta)$-LRCs via monomial-Cartesian codes, obtained by evaluating multivariate monomials on Cartesian products of multiplicative subgroups. Both are compared with the present construction in Section~\ref{sec:mp}.

\subsection{Our Motivation and Results}

To date, among the AG constructions of optimal LRCs the longest codes appear in~\cite{b19}, where Norm--Trace curves yield lengths of order $O(q^{2})$. This naturally motivates us to seek other ways to obtain optimal LRCs with quadratic lengths.

A widely adopted method for constructing optimal LRCs from AG codes is to select places that split completely in an extension of function fields and to evaluate a suitable function space at the places lying over them. Following this idea, we look for curves for which both the extension degree and the number of completely split fibers grow linearly with $q$, and the Kummer curves $Y^{s}=G(X)$ with $s\mid q-1$ turn out to be a natural choice.

In Section~\ref{sec:framework} we build the framework of optimal locally repairable codes via Kummer curves $y^s=G(x)$. Writing $\deg(G)=e$, then when $(r-1)e\le s$ and $1\le t<\ell$, evaluation of
\begin{equation*}
V_{t,r}=\Big\{f_{0}(x)+\sum_{i=1}^{r-1}y^{i}f_{i}(x):\ \deg f_{0}\le t,\ \deg f_{i}\le t-1\Big\}
\end{equation*}
on the $\ell$ completely split fibers gives an optimal $q$-ary $(r,s+1-r)$-LRC with parameters $[\ell s,tr+1,(\ell-t)s]_{q}$. We then give two explicit families using this framework, and both families have code length attaining the order $O(q^2)$.

In Section~\ref{sec:length} we bound the length as
$$n\leq\frac{(q-1)^2}{h(r-1)},$$
writing $h=(q-1)/s$ for the order of $(\mathbb{F}_{q}^{*})^{s}$. Then we give two explicit families with code length attaining the bounds, that is, the following main theorem:
\begin{theorem}[Main Result]\label{thm:main}
Let $q$ be an odd prime power and let $r\ge 3$. Assume
\begin{equation*}
2(r-1)\mid q-1,\qquad e=\frac{q-1}{2(r-1)}\ge 2 .
\end{equation*}
There exist $a,c\in\mathbb{F}_{q}^{*}$ such that the function field of the Kummer curve
\begin{equation*}
Y^{(q-1)/2}=aX^{e}+c
\end{equation*}
has places with nonzero $y$-value and lying over exactly $2e$ rational places in $\Fqx$, and these places completely split in $E$.

Furthermore, for every $1\le t\le e$, there is an optimal $q$-ary $(r,\delta)$-locally repairable code with
\begin{align*}
n&=2(r-1)e^{2}=\frac{(q-1)^{2}}{2(r-1)},\qquad k=tr+1,\\
d&=(2e-t)(r-1)e,\qquad \delta=(r-1)(e-1).
\end{align*}
For fixed $r$ and prime powers $q\to\infty$ satisfying $2(r-1)\mid q-1$, the family in Theorem~\ref{thm:main} satisfies
\begin{equation*}
n=O(q^{2}),\qquad \delta=O(q),\qquad \frac{d}{n}=1-\frac{t}{2e}\ge\frac{1}{2}.
\end{equation*}
\end{theorem}

In Section~\ref{sec:mp}, we reveal the structure of the framework given in Section~\ref{sec:framework}. Our code $\Kum$ is the matrix-product code $[C_{0},\dots,C_{r-1}]{A}$ with an NSC Vandermonde matrix $A$ and constituent codes $C_{i}=\GRS_{t}(\alpha,\beta^{i})$, while the naive comparison code $\Cbase$, built from Reed--Solomon codes only, has the same length, dimension and locality. We prove
\begin{equation*}
d(\Kum)-d(\Cbase)=\max\{0,\ (r-1)(\ell-t+1)-s\},
\end{equation*}
thus our codes have a strictly larger minimum distance exactly in the regime $(r-1)(\ell-t+1)>s$. This answer several questions of parameters regions leaving in the previous sections.

Finally, in Section~\ref{sec:degree} we show that the degree condition $(r-1)e\leq s$ of the framework in Section~\ref{sec:framework} cannot be removed. If $(r-1)e>s$, then the code length of every optimal code produced by the framework cannot reach the bounds in Section~\ref{sec:length}. Long code length will cause the loss of optimality, but not too much: we present an explicit family of Kummer codes via curves with $(r-1)e\geq s$, and obtain code length exceeding the bounds in Section~\ref{sec:length}. Its minimum distance has only a tiny gap with the Singleton-type bound.

The paper is organized as follows. Section~\ref{sec:prelim} collects the prerequisites. Section~\ref{sec:framework} presents the framework together with explicit examples. Section~\ref{sec:length} proves the length bounds and constructs the codes with lengths attaining them. In Section~\ref{sec:mp}, we describe the matrix-product structure of our framework, and compare the construction with the nested constructions. Finally, Section~\ref{sec:degree} discusses the degree condition and near-optimal codes.

\section{Preliminaries}\label{sec:prelim}

This chapter collects the necessary preliminaries that will be invoked throughout the remainder of the paper.

\subsection{Function Fields and Kummer Extensions}

Let $K/\Fq$ be an algebraic function field, i.e., a finitely generated extension of $\Fq$ of transcendence degree one in which $\Fq$ is algebraically closed. A \emph{place} $P$ of $K$ is the maximal ideal of a valuation ring of $K$; its \emph{degree} $\deg P$ is the degree of the residue field over $\Fq$.

A place $P$ is called \emph{rational} if $\deg P=1$. Rational places correspond to rational points of any smooth projective model of $K$, and we shall not distinguish between them.

For a finite extension $K'/K$ and $P'\mid P$, let $e(P'\mid P)$ and $f(P'\mid P)$ be the ramification index and the residue degree, so that $\sum_{P'\mid P}e(P'\mid P)f(P'\mid P)=[K':K]$. If $K'/K$ is Galois and $P$ is rational, then $P$ is \emph{completely split} if it has $[K':K]$ extensions in $K'$, and the set of these extensions is the \emph{fiber} of $P$.

\begin{definition}\label{def:kummer}
Let $G(X)\in\Fq[X]$ be square-free of degree $e$, and suppose that $T^{s}-G(x)$ is irreducible over $\Fqx$. Then $E=\mathbb{F}_{q}(x,y)$ with $y^{s}=G(x)$ is a \emph{Kummer extension} of $\Fqx$, and the model
\begin{equation*}
y^{s}=G(x)
\end{equation*}
is called a \emph{Kummer curve}.
\end{definition}

Let $s$ be a positive integer with $p\nmid s$ and $\mu_{s}\subseteq\Fq$, where
\begin{equation*}
\mu_{s}=\{\zeta_{s}^{j}\mid 0\le j\le s-1\},
\end{equation*}
where $\zeta_{s}$ is a primitive $s$-th root of unity. Then the extension $E/\Fqx$ is cyclic of degree $s$, generated by $\sigma_{s}:x\mapsto x,\ y\mapsto\zeta_{s}y$.

\begin{theorem}\label{thm:genus}
Let $E/\Fqx$ be as in Definition~\ref{def:kummer}. Then the genus of $E$ is
\begin{equation}\label{eq:genus}
g(E)=\frac{(s-1)(e-1)-(d-1)}{2},\qquad d=\gcd(s,e).
\end{equation}
\end{theorem}

\begin{proof}
Let \(\bar{\mathbb{F}}_{q}\) denote the algebraic closure of \(\Fq\). Passing to $\bar{E}=E\otimes_{\Fq}\bar{\mathbb{F}}_{q}$ and applying Riemann--Hurwitz to $\bar{E}/\bar{\mathbb{F}}_{q}(x)$ gives $$2g(\bar{E})-2=-2s+\sum_{P}d_{P}$$
with $d_{P}=e_{P}-1$, since $p\nmid s$. The $e$ zeros of $G$ are totally ramified with index $s$, contributing $e(s-1)$; the place at infinity, at which $v_{\infty}(G)=-e$, splits into $d=\gcd(s,e)$ places of index $s/d$, contributing $s-d$; all remaining places split into $s$ distinct places $(\alpha,\beta)$ with $\beta^{s}=G(\alpha)$. Hence $2g(\bar{E})-2=-2s+e(s-1)+s-d$, and $g(E)=g(\bar{E})$ is as claimed.
\end{proof}

\begin{lemma}\label{lem:kummer-criterion}
Let $s\mid n$, so that $\mu_{s}\subseteq\F_q$, and let $f\in\F_q[x]$ be nonzero. Then $y^{s}-f(x)$ is irreducible in $\F_q(x)[y]$ if and only if $f\notin\F_q(x)^{d}$ for every prime divisor $d$ of $s$.
\end{lemma}
\begin{proof}
This is the standard consequence of Kummer theory: since $\mu_{s}\subseteq\F_q$, the extension $\F_q(x)(f^{1/s})/\F_q(x)$ is Kummer, and its degree equals the order of the image of $f$ in $\F_q(x)^{*}/(\F_q(x)^{*})^{s}$, which is $s$ precisely when $f$ is not a $d$-th power for any proper divisor $d$ of $s$. Equivalently, one checks the prime divisors of $s$ one at a time by Capelli's lemma.
\end{proof}

\begin{lemma}\label{lem:simple}
If $0$ is a simple root of $f$, that is, $f(0)=0$ and $f'(0)\neq0$, then $f\notin\F_q(x)^{d}$ for every $d\ge2$. Hence $y^{s}=f(x)$ is irreducible for every $s\ge2$ with $s\mid n$.
\end{lemma}
\begin{proof}
If $f=u^{d}$ with $u\in\F_q(x)^{*}$, then $\ord_{0}f=d\cdot\ord_{0}u$, so $d$ divides $\ord_{0}f$; but $0$ being a simple root means $\ord_{0}f=1$, which is impossible for $d\ge2$. Apply Lemma~\ref{lem:kummer-criterion} to each prime divisor $d$ of $s$.
\end{proof}

\subsection{Algebraic-Geometric Codes}
\label{sec:algebraic-geometraic-codes}

Let $P_{1},P_{2},\dots,P_{n}$ be $n$ distinct rational places of a function field $K/\Fq$, and denote
\begin{equation*}
D=P_{1}+P_{2}+\cdots+P_{n}.
\end{equation*}
Choose another divisor $G\in\Div(K)$ whose support is disjoint from that of $D$ (i.e., $P_{i}\notin\supp(G)$ for each $i$).
\begin{definition}
Define the evaluation map $\mathrm{ev}_{D}:\mathcal{L}(G)\to\mathbb{F}_{q}^{n}$ by
\begin{equation*}
\mathrm{ev}_{D}(f)=(f(P_{1}),f(P_{2}),\dots,f(P_{n})),
\end{equation*}
The image of $\operatorname{ev}_D|_V$,
\begin{equation*}
C(D,V)=\{\mathrm{ev}_{D}(f)\mid f\in V\},
\end{equation*}
where $V$ is a subspace of $\mathcal{L}(G)$, is called a functional algebraic-geometric code, or just algebraic-geometric code (AG code).
\end{definition}

\subsection{Locally Repairable Codes}

\begin{definition}\label{def:lrc}
A coordinate $i\in[n]$ of a linear code $C\le\mathbb{F}_{q}^{n}$ has \emph{$(r,\delta)$-locality} if there is $R_{i}\subseteq[n]$ with $i\in R_{i}$, $|R_{i}|\le r+\delta-1$ and $d(C|_{R_{i}})\ge\delta$. The code $C$ is an \emph{$(r,\delta)$-LRC} if every coordinate has $(r,\delta)$-locality.
\end{definition}

We shall use the following lemma:

\begin{lemma}\label{lem:loc}
Let $C\le\mathbb{F}_{q}^{n}$ and let $R_{1},\dots,R_{m}$ cover $[n]$. If $|R_{j}|\le r+\delta-1$ and $d(C|_{R_{j}})\ge\delta$ for every $j$, then $C$ is an $(r,\delta)$-LRC. In particular, it suffices that every $C|_{R_{j}}$ be an $[r+\delta-1,r,\delta]_{q}$ MDS code.
\end{lemma}

\begin{proof}
Every $i$ lies in some $R_{j}$, which is then a repair group of $i$; the last assertion follows from the parameters of an MDS code.
\end{proof}

A $q$-ary $(r,\delta)$-LRC with parameters $[n,k,d]_{q}$ satisfies the Singleton-type bound
\begin{equation}\label{eq:bound}
d\le n-k+1-\left(\left\lceil\frac{k}{r}\right\rceil-1\right)(\delta-1),
\end{equation}
and is called \emph{optimal} if \eqref{eq:bound} holds with equality.

\subsection{Matrix-Product Codes via NSC Matrices}

Let $A\in\mathbb{F}_{q}^{r\times s}$ with $r<s$. $A$ is \emph{nonsingular by columns} (NSC) if, for every $1\le u\le r$, each $u\times u$ submatrix formed by the first $u$ rows and any $u$ columns is nonsingular; equivalently, the first $u$ rows generate an $[s,u,s-u+1]_{q}$ MDS code. For length-$\ell$ codes $C_{0},\dots,C_{r-1}$, the \emph{matrix-product code} is
\begin{equation*}
[C_{0},\dots,C_{r-1}]{A}=\Big\{\Big(\sum_{i=0}^{r-1}a_{ij}c_{i}\Big)_{j=1}^{s}:\ c_{i}\in C_{i}\Big\},
\end{equation*}
which has $s$ blocks and length $\ell s$.

\begin{theorem}\label{thm:mpgen}
Let $1\le t<\ell$ and $2\le r<s$. Let $A\in\mathbb{F}_{q}^{r\times s}$ be NSC and let $\mathbb{F}_{q}^{\ell}\supseteq C_{0}\supseteq\cdots\supseteq C_{r-1}$ be MDS codes of dimensions $\ell\ge k_{0}\ge\cdots\ge k_{r-1}\ge1$ with $\sum_{i}k_{i}=tr+1$. Then $C=[C_{0},\dots,C_{r-1}]{A}$ has length $\ell s$, dimension $tr+1$, is an $(r,s+1-r)$-LRC, and
\begin{equation}\label{eq:mpd}
d(C)=\min_{0\le i\le r-1}(s-i)(\ell-k_{i}+1).
\end{equation}
Moreover $C$ is optimal with respect to \eqref{eq:bound} if and only if $(k_{0},\dots,k_{r-1})=(t+1,t,\dots,t)$ and $(r-1)(\ell-t+1)\le s$.
\end{theorem}

\begin{proof}
Since $A$ is NSC, the matrix $A_{i}$ of its first $i+1$ rows generates a code of minimum distance $s-i$, and the matrix-product bound gives $d(C)\ge\min_{i}(s-i)(\ell-k_{i}+1)$; see~\cite{b21},~\cite{b14}. For the reverse inequality, fix $i$ and a minimum-weight word $c\in C_{i}$. Since the constituents are nested, $c\in C_{j}$ for $j\le i$; choosing $\lambda$ with $\wt(\lambda A_{i})=s-i$ and setting $c_{j}=\lambda_{j}c$ for $j\le i$ and $c_{j}=0$ otherwise yields a word of weight $(s-i)(\ell-k_{i}+1)$, proving \eqref{eq:mpd}.

The NSC property gives $\mathrm{rank}\,A=r$, so the encoding map is injective and $\dim C=\sum_{i}k_{i}=tr+1$. The projection of $C$ to the $s$ coordinates of any block is the row code of $A$, an $[s,r,s-r+1]_{q}$ MDS code, so $C$ is an $(r,s+1-r)$-LRC by Lemma~\ref{lem:loc}. With these parameters \eqref{eq:bound} reads $d(C)\le s(\ell-t)$. If $C$ is optimal, the term $i=0$ of \eqref{eq:mpd} gives $k_{0}\le t+1$, while monotonicity and $\sum_{i}k_{i}=tr+1$ give $k_{0}\ge\lceil(tr+1)/r\rceil=t+1$, hence $k_{0}=t+1$; if $k_{i}=t+1$ for some $i\ge1$ then the $i$-th term equals $(s-i)(\ell-t)<s(\ell-t)$, a contradiction, so $k_{i}\le t$ and the dimension sum forces $k_{i}=t$. Then \eqref{eq:mpd} becomes $\min\{s(\ell-t),(s-r+1)(\ell-t+1)\}$, which equals $s(\ell-t)$ exactly when $(r-1)(\ell-t+1)\le s$.
\end{proof}

\subsection{Reed--Solomon Codes}

For a tuple $A=(\alpha_{1},\dots,\alpha_{m})$ of distinct elements of $\Fq$, a multiplier vector $v=(v_{1},\dots,v_{m})\in(\mathbb{F}_{q}^{*})^{m}$, and $1\le k\le m$, the Generalized Reed--Solomon Code, or GRS code, is defined as
\begin{equation*}
\GRS_{k}(A,v)=\left\{(v_{j}f(\alpha_{j}))_{j=1}^{m}:\ f\in\Fq[T],\ \deg f<k\right\}.
\end{equation*}
The Reed--Solomon code $\RS_{k}(A)$, or RS code, is obtained by taking all multipliers equal to $1$. Both codes are MDS.

\section{Optimal $(r,\delta)$-locally repairable codes from Kummer extensions}\label{sec:framework}

In this section, we propose a general framework for constructing optimal $(r,\delta)$-locally repairable codes from Kummer extensions. In particular, we provide two simple explicit families of optimal $(r,\delta)$ locally repairable codes for \(r = 3\) and \(r = 4\).

\subsection{A framework of construction of optimal  $(r,\delta)$-locally repairable codes}
Let $q$ be a prime power and $\F_q$ be the finite field with exactly $q$ elements.
Let $s$ be a positive integer with $s\mid (q-1)$, let $G(X)\in\Fq[X]$ be a polynomial with degree $e\ge1$ and assume that $Y^{s}-G(X)$ is irreducible over $\Fqx$. Choose distinct $\alpha_{1},\dots,\alpha_{\ell}\in\Fq$ and nonzero $\beta_{1},\dots,\beta_{\ell}\in\Fq$ such that
\begin{equation*}
G(\alpha_{j})=\beta_{j}^{s}\qquad(1\le j\le\ell),
\end{equation*}
and let $E=\mathbb{F}_{q}(x,y)$ with $y^{s}=G(x)$. Let $\zeta_s$ be a primitive $s$-th root of unity in $\mathbb{F}_q^*$.

From the discussion in Section~\ref{sec:algebraic-geometraic-codes}, we identify three core ingredients in the framework of an algebraic-geometric code: the function field of the underlying curve, the evaluation divisor \(D\), and the function space \(V\). The function field $E$ has been given above, and the places we select for evaluation form the union of the completely split fibers
\begin{equation*}
\bigcup_{j=1}^{\ell}\big\{(\alpha_{j},\beta_{j}\zeta_{s}^{i})\mid 0\le i\le s-1\big\}
\end{equation*}
over the places $x=\alpha_{j}$ of $\Fqx$, so that there are $\ell s$ of them.

Finally, for $2\le r<s$ and $t\ge1$, the function space is given as
\begin{gather*}
V_{t,r}=\Big\{f_{0}(x)+\sum_{i=1}^{r-1}y^{i}f_{i}(x):\ \deg f_{0}(x)\le t,\ \deg f_{i}(x)\le t-1 \Big\}.\\
\end{gather*}

\begin{lemma}\label{lem:pole}
Assume $(r-1)e\le s$.
 Let $E=\F_q(x,y)$ be the Kummer extension of $\Fqx$ given by
 $$y^s=G(x).$$
 Let $(x)_\infty$ be the pole divisor of $x$ in the function field $E$. Then we have 
 $V_{t,r}\subseteq\mathcal{L}(t\cdot (x)_{\infty})$. Consequently, every nonzero function $f(x)\in V_{t,r}$ has at most $ts$ zeros.
\end{lemma}

\begin{proof}
Since the degree of field extension $E/\Fqx$ is $[E:\Fqx]=s$, we have $$\deg(x)_{\infty}=[E:\Fqx]=s$$ by \cite[Theorem 1.4.11]{b20}.
Since $y^{s}=G(x)$ and $G(x)$ is a polynomial with degree $e$, the element $y$ has no pole outside $\supp((x)_{\infty})$ and
$$s\cdot (y)_{\infty}=e\cdot (x)_{\infty}.$$
The pole divisors of $f_i(x)$ are upper bounded by $(f_{0}(x))_{\infty}\le t\cdot (x)_{\infty}$ and
\begin{align*}
(y^{i}f_{i}(x))_{\infty}&= i\cdot (y)_{\infty}+\deg(f_i(x))\cdot (x)_{\infty}\\
&=\left(\frac{ie}{s}+t-1\right)(x)_{\infty}\le t\cdot (x)_{\infty}
\end{align*}
for $1\le i\le r-1$.
Thus, we have $V_{t,r}\subseteq\mathcal{L}(t\cdot (x)_{\infty})$ and hence $\deg (f(x)_{0})=\deg(f(x)_{\infty})\le ts$ for any nonzero function $f(x)\in V_{t,r}$.
\end{proof}

With all the core ingredients in place, we are now ready to present the general framework for our Kummer codes:

\begin{theorem}\label{thm:framework}
Assume $(r-1)e\le s$ and $1\le t<\ell$. Evaluation of $V_{t,r}$ at the $\ell s$ selected places gives an optimal
\begin{equation*}
[\ell s,\ tr+1,\ (\ell-t)s]_{q}
\end{equation*}
$(r,s+1-r)$-LRC.
\end{theorem}

\begin{proof}
The code is obtained from evaluating functions in $V_{t,r}$ on the $\ell s$ rational places of $E$, it is clear that its length is $n=\ell s$.
Since $Y^{s}-G(x)$ is the minimal polynomial of $y$ over $\Fqx$, the functions $1,y,\dots,y^{s-1}$ are linearly independent over $\Fqx$ and hence $\dim (V_{t,r})=(t+1)+(r-1)t=tr+1$. By Lemma~\ref{lem:pole}, a nonzero $f(x)\in V_{t,r}$ vanishes at no more than $ts<\ell s$ rational places. Thus, the evaluation map is injective, and the dimension of this code is $$k=\dim(V_{t,r})=tr+1.$$ 

Let $P_{i,j}$ be the common zero of $x-\alpha_{j}$ and $y-\beta_j\zeta_s^i$. 
On each fiber $\mathcal{P}_j=\{P_{1,j}, P_{2,j},\cdots, P_{s,j}\}$ over $\alpha_{j}$ with $1\le j\le \ell$, the evaluation of $f(x)=f_{0}(x)+\sum_{i=1}^{r-1}y^{i}f_{i}(x)$ at each fiber $\mathcal{P}_j$ is equal to the evaluation of $P_{j}(Z)=f_{0}(\alpha_{j})+\sum_{i=1}^{r-1}\beta_{j}^{i}f_{i}(\alpha_{j})Z^{i}$ at the set of $s$-th roots of unity
$\mu_{s}$. Therefore, the restriction of the code to each fiber is an $[s,r,s-r+1]_{q}$ Reed--Solomon code and hence the code is an $(r,s+1-r)$-locally repairable code by Lemma~\ref{lem:loc}. In essence, the property of locality follows from the Langrange's interpolation formula. 

This code is a subcode of algebraic geometry code, by \cite[Theorem 2.2.2]{b20}, its minimum distance is lower bounded by $$d\ge n-\deg(t\cdot (x)_\infty)=(\ell-t)s.$$
Since $\lceil(tr+1)/r\rceil=t+1$ and $\delta=r-s+1$, the Singleton-type bound \eqref{eq:bound} reads $$d\le\ell s-(tr+1)+1-t(s-r)=(\ell-t)s.$$ 
Thus, this $[\ell s,\ tr+1,\ (\ell-t)s]_{q}$-linear code is an optimal $(r,r-s+1)$-locally repairable code. 
\end{proof}

In~\cite{b19}, the authors construct a family of optimal locally repairable codes via Norm-Trace curves, which is presented as a special case of superelliptic curve constructions. Our framework subsumes this family of Norm-Trace codes, and exhibits the extra freedom than the superelliptic curve approach.

\begin{example}[Norm--Trace curves]\label{ex:nt}
Let $q$ be a prime power, $n\ge2$, and $Q=q^{n}$; the Norm--Trace curve over $\mathbb{F}_{Q}$ is
\begin{equation*}
y^{M}=\Tr_{Q/q}(x)=x^{q^{n-1}}+x^{q^{n-2}}+\cdots+x,\qquad M=\frac{Q-1}{q-1}.
\end{equation*}
Since $M\mid Q-1$, we have $\mu_{M}\subseteq\mathbb{F}_{Q}^{*}$, and since $q^{i}$ is divisible by $p$ for $i\ge1$, the derivative of $\Tr_{Q/q}(X)$ equals $1$; thus $\Tr_{Q/q}(X)$ is square-free and $Y^{M}-\Tr_{Q/q}(X)$ is irreducible over $\mathbb{F}_{Q}(X)$. Hence the Norm--Trace curve is a Kummer curve in the sense of Definition~\ref{def:kummer}, with $s=M$ and $e=q^{n-1}$. More generally, the curves $y^{M}=\Tr_{Q/q^{c}}(x)$ used in~\cite[Lemma V.2]{b19}, where $M=(Q-1)/(b(q-1))$ and $c\mid n$, are Kummer curves with $e=q^{n-c}$.

With this dictionary, Theorems~V.1(ii) and V.2(ii) of~\cite{b19} are instances of Theorem~\ref{thm:framework}: taking $s=M$ and $e=N=q^{n-c}$, their condition $r=\lfloor(M-1)/N\rfloor+1-b'$ is precisely $r\le 1+\lfloor s/e\rfloor$, that is, $(r-1)e\le s$, and their $\delta=M+1-r$ is $s+1-r$; the selected places and the function space are the same as ours. The difference is that~\cite{b19} works with superelliptic curves, which requires $\gcd(M,N)=1$, whereas Theorem~\ref{thm:framework} only requires irreducibility. Our setting therefore contains the boundary case $(r-1)e=s$ with $\gcd(s,e)>1$, which is used by both families below, and it also allows the Kummer exponent to be chosen freely among the divisors of $q-1$ rather than being tied to the cofactor $(Q-1)/(q-1)$.
\end{example}

\begin{remark}
In the setting of Example~\ref{ex:nt} one has $e=s/(r-1)$ only when $r=2$; to reach larger localities the Norm--Trace families take $c\ge2$, which divides the length by $q^{c-1}$. This is the reason why the families below, which allow arbitrary $r$ with $e=s/(r-1)$, reach the Length Capacity of Section~\ref{sec:length} for every $r$. We refer to Section~\ref{sec:mp} for a quantitative comparison.
\end{remark}

\subsection{A Family with Locality $r=3$}\label{sec:fam1}

We now use Theorem~\ref{thm:framework} to build an explicit family whose in the situation of $r=3$. Throughout, $q$ is a prime power with $24\mid q-1$, $\theta$ is a primitive element of $\Fq$, and
\begin{equation*}
\omega=\theta^{(q-1)/3},\qquad \omega^{3}=1,\quad \omega\neq1,\quad 1+\omega+\omega^{2}=0 .
\end{equation*}

\begin{proposition}\label{prop:fam1}
Let $q$ be a prime power with $12\mid q-1$, put
\begin{equation*}
s=\frac{q-1}{3},\qquad m=\frac{s}{4},\qquad e=2m,\qquad r=3,
\end{equation*}
and let
\begin{equation*}
P(Z)=\frac{(\omega+2)Z^{2}-(2\omega+1)Z+(\omega+2)}{3}\in\Fq[Z].
\end{equation*}
Then $P(\mu_{3})=(1,1,\omega)\subseteq\mu_{3}$, $P$ is square-free, and the Kummer curve $y^{s}=P(x^{m})$ has $\ell=3m$ completely split fibers. For every $1\le t\le m$, the construction of Theorem~\ref{thm:framework} gives an optimal
\begin{equation*}
\big[\,3ms,\ 3t+1,\ (3m-t)s\,\big]_{q}
\end{equation*}
$(3,s-2)$-LRC of length $n=12m^{2}$ and relative distance $\rho=1-t/(3m)\ge2/3$.
\end{proposition}

\begin{proof}
A direct computation using $1+\omega+\omega^{2}=0$ gives $P(1)=P(\omega)=1$ and $P(\omega^{2})=\omega$, and
\begin{equation*}
\operatorname{disc}(P)=-\frac{4\omega+5}{3},
\end{equation*}
which cannot vanish: $4\omega+5=0$ and $1+\omega+\omega^{2}=0$ together give $21=0$, that is, $q\in\{3,7\}$, excluded by $12\mid q-1$. Hence $P$ is square-free, and so is $P(x^{m})$, as $p\nmid m$; therefore $y^{s}=P(x^{m})$ is a Kummer curve.

Since $(q-1)/3=4m$, the elements $\alpha_{a}=\theta^{4a}$, $0\le a<3m$, are distinct and satisfy $\alpha_{a}^{m}=\omega^{a}$. As $P(\omega^{a})\in\mu_{3}=(\mathbb{F}_{q}^{*})^{s}$, we may choose $\beta_{a}$ with $\beta_{a}^{s}=P(\omega^{a})$, and then the $s$ points $(\alpha_{a},\beta_{a}\zeta)$ lie on the curve. Thus $\ell=3m$ fibers split completely. Finally $(r-1)e=2\cdot2m=4m=s$, so Theorem~\ref{thm:framework} applies and yields $n=3ms=12m^{2}$ and $\rho=1-t/(3m)$.
\end{proof}

\subsection{A Family with Locality $r=4$}\label{sec:fam2}

The second family is obtained from a different quadratic $P$, and its locality is four.

\begin{proposition}\label{prop:fam2}
Let $q$ be a prime power with $24\mid q-1$, put
\begin{equation*}
s=\frac{q-1}{4},\qquad m=\frac{s}{6},\qquad e=2m,\qquad r=4,
\end{equation*}
and let
\begin{equation*}
P(Z)=\frac{1-2\omega Z-2\omega^{2}Z^{2}}{3}\in\Fq[Z].
\end{equation*}
Then $P(\mu_{3})=(1,1,-1)\subseteq\mu_{4}$, $P$ is square-free, and the Kummer curve $y^{s}=P(x^{m})$ has $\ell=3m$ completely split fibers. For every $1\le t\le m$, the construction of Theorem~\ref{thm:framework} gives an optimal
\begin{equation*}
\big[\,3ms,\ 4t+1,\ (3m-t)s\,\big]_{q}
\end{equation*}
$(4,s-3)$-LRC of length $n=18m^{2}$ and relative distance $\rho=1-t/(3m)\ge2/3$.
\end{proposition}

\begin{proof}
Again $1+\omega+\omega^{2}=0$ gives $P(1)=P(\omega)=1$ and $P(\omega^{2})=-1$, and $\operatorname{disc}(P)=4\omega^{2}/3\neq0$, so $P$ and $P(x^{m})$ are square-free and $y^{s}=P(x^{m})$ is a Kummer curve. Since $(q-1)/3=8m$, the elements $\alpha_{a}=\theta^{8a}$, $0\le a<3m$, are distinct with $\alpha_{a}^{m}=\omega^{a}$; as $P(\omega^{a})\in\{1,-1\}\subseteq\mu_{4}=(\mathbb{F}_{q}^{*})^{s}$, the fibers over them split completely, giving $\ell=3m$. Finally $(r-1)e=3\cdot2m=6m=s$, and Theorem~\ref{thm:framework} applies.
\end{proof}

\section{The Length Capacity}\label{sec:length}

Code length serves as a key performance metric for error-correcting codes. Having developed the general framework for Kummer codes in the previous section, we are naturally motivated to characterize the maximum attainable code length within this framework. Accordingly, this chapter presents a tight upper bound on the code length parameterized by \(h\), and constructs two explicit families of codes that attain this bound for \(h = 1\) and \(h = 2\), respectively.

In the rest of this paper, let
\begin{equation*}
h=\frac{q-1}{s}
\end{equation*}
be the order of the subgroup $(\mathbb{F}_{q}^{*})^{s}$ of nonzero $s$-th powers in $\Fq$.

\begin{theorem}\label{thm:bound}
Choose a Kummer curve and construct a code according to Theorem~\ref{thm:framework}, then the code satisfies
\begin{equation}
    \label{eq:the-length-capacity}
    n\leq (q-1)\lfloor\frac{q-1}{h(r-1)}\rfloor
\end{equation}
\end{theorem}

\begin{proof}
For each nonzero $s$-th power $b$, the equation $G(X)=b$ has at most $e$ roots in $\Fq$; hence $\ell\le he$ and
$$n=\ell s\le e(q-1).$$
Combining $(r-1)e\le s$ with $s\le q-1$ gives $e(q-1)\le(q-1)s/(r-1)$, then we yield \eqref{eq:the-length-capacity}.
\end{proof}

We call the upper bound above the Length Capacity of the chosen Kummer curve, and denote it as

$$\mathcal{N}_{q,r}(h)=(q-1)\lfloor\frac{q-1}{h(r-1)}\rfloor$$

\subsection{Family attaining the Length Capacity with $h=1$}\label{sec:h1}

The first example uses a single $y^{s}$-value, so that $h=1$ and $s=q-1$; the capacity then reads $(q-1)^{2}/(r-1)$.

\begin{proposition}\label{prop:h1}
Let $q$ be odd, $2\le r<q-1$ with $(r-1)\mid q-1$, and put
\begin{equation*}
s=q-1,\qquad e_{0}=\frac{q-1}{r-1}.
\end{equation*}
For $c\in\Fq\setminus\{0,1\}$ the polynomial $G_{0}(X)=(1-c)X^{e_{0}}+c$ defines a Kummer curve $Y^{q-1}=G_{0}(X)$ with $e_{0}$ completely split fibers. For every $1\le t<e_{0}$ these give an optimal
\begin{equation*}
\big[\,e_{0}(q-1),\ tr+1,\ (e_{0}-t)(q-1)\,\big]_{q}
\end{equation*}
$(r,q-r)$-LRC of length $e_{0}(q-1)=(q-1)^{2}/(r-1)=\mathcal{N}_{q,r}(1)$.
\end{proposition}

\begin{proof}
Here $(\mathbb{F}_{q}^{\times})^{s}=\{1\}$, so a rational place $x=\alpha\neq\infty$ splits completely exactly when $G_{0}(\alpha)=1$, i.e., when $(1-c)(\alpha^{e_{0}}-1)=0$; this has $e_{0}$ solutions in $\Fq$. As $p\nmid e_{0}$ and $G_{0}$ is square-free with $G_{0}(0)=c\neq0$, the curve is Kummer, and since $(r-1)e_{0}=s$ Theorem~\ref{thm:framework} applies with $\ell=e_{0}$.
\end{proof}

\subsection{Family attaining the Length Capacity with $h=2$}\label{sec:h2}

At this time, $h=2$, $s=\frac{q-1}{2}$, and $1,-1$ are the only $y^{s}$-values of the selected places. Then $\mathcal{N}_{q,r}(2)=n=\ell s\leq e(q-1)$ forces $\ell=2e$ and $e=\frac{q-1}{2(r-1)}$. It remains to exhibit a polynomial meeting the parameters.

Let $q$ be odd, $r\ge3$, and assume
\begin{equation*}
2(r-1)\mid(q-1),\qquad e=\frac{q-1}{2(r-1)}\ge2;
\end{equation*}
set $s=(q-1)/2=(r-1)e$. The subgroup $H=(\mathbb{F}_{q}^{\times})^{e}$ has order $2(r-1)\ge4$, so we may choose $\omega\in H\setminus\{1,-1\}$ and put
\begin{equation}\label{eq:G2}
a=\frac{2}{1-\omega},\qquad c=1-a,\qquad G(X)=aX^{e}+c .
\end{equation}

\begin{theorem}\label{thm:h2}
Let $E$ be the Kummer function field with model $Y^{s}=G(X)$, $G$ as in \eqref{eq:G2}. Then $G(X)=1$ has the $e$ roots of $X^{e}=1$ and $G(X)=-1$ the $e$ roots of $X^{e}=\omega$; consequently $E$ has $2e$ completely split fibers. For every $1\le t<\ell\le2e$, evaluation on any $\ell$ of them gives an optimal
\begin{equation*}
[\ell s,\ tr+1,\ (\ell-t)s]_{q}
\end{equation*}
$(r,s+1-r)$-LRC. When all $\ell=2e$ are used,
\begin{equation*}
n=2es=e(q-1)=\frac{(q-1)^{2}}{2(r-1)},
\end{equation*}
so the capacity $\mathcal{N}_{q,r}(2)$ is attained.
\end{theorem}

\begin{proof}
From \eqref{eq:G2}, $G(u)=1$ is equivalent to $a(u^{e}-1)=0$ and $G(u)=-1$ to $a(u^{e}-\omega)=0$; both equations have $e$ distinct solutions, since $\omega\in H$ is an $e$-th power and $p\nmid e$. Each solution $\alpha$ satisfies $G(\alpha)=\pm1\in(\mathbb{F}_{q}^{\times})^{s}$, so the fiber over $\alpha$ splits completely, and $2e$ fibers are obtained. Moreover $G$ is square-free with $G(0)=c\neq0$, so $E$ is a Kummer function field. Since $(r-1)e=s$, Theorem~\ref{thm:framework} applies and gives the stated parameters; for $\ell=2e$ the length is $2es=e(q-1)$, which is $\mathcal{N}_{q,r}(2)$.
\end{proof}

\section{Matrix-Product Representation}\label{sec:mp}

We have constructed the framework and explicit families of our Kummer codes, with the code length of all families above attaining $O(q^2)$. However, according to the main result Theorem~\ref{thm:main}, there are still two questions open:
\begin{itemize}
    \item Since the code length of family in Theorem~\ref{thm:h2} is half of that in Proposition~\ref{prop:h1}, why we choose it as the main result?
    \item Although the framework allows $1\le t<\ell$, why $t$ is restricted to $1\le t\le e$ in Theorem~\ref{thm:main}
\end{itemize}
Both questions are answered by the matrix-product structure of our codes, which is revealed in this section.

\subsection{The Representation}

Returning to the setup of Section~\ref{sec:framework}, put $\alpha=(\alpha_{1},\dots,\alpha_{\ell})$, $\beta=(\beta_{1},\dots,\beta_{\ell})$ and $\beta^{i}=(\beta_{1}^{i},\dots,\beta_{\ell}^{i})$. Fix an ordering $\{\zeta_{1},\dots,\zeta_{s}\}$ of $\mu_{s}$ and let
\begin{equation*}
A_{s}=(\zeta_{j}^{i})_{0\le i\le r-1,\ 1\le j\le s}
\end{equation*}
be the corresponding Vandermonde matrix, which is NSC. Set $C_{0}=\RS_{t+1}(\alpha)$ and $C_{i}=\GRS_{t}(\alpha,\beta^{i})$ for $1\le i\le r-1$; all these codes are MDS of length $\ell$.

\begin{theorem}\label{thm:mp}
The code of Theorem~\ref{thm:framework} coincides with $[C_{0},C_{1},\dots,C_{r-1}]{A_{s}}$.
\end{theorem}

\begin{proof}
Use the notation above to rewrite the set of evaluation places in Theorem~\ref{thm:framework} as
\begin{equation*}
P=\bigcup_{j=1}^{s}\left\{(\alpha_{i},\beta_{i}\zeta_{j})\mid 1\le i\le \ell\right\}
\end{equation*}
thus dividing it into $s$ blocks. For $F=f_{0}(x)+\sum_{i=1}^{r-1}y^{i}f_{i}(x)\in V_{t,r}$, put
\begin{equation*}
c_{0}=\left(f_{0}(\alpha_{j})\right)_{j=1}^{\ell},\qquad c_{i}=\left(\beta_{j}^{i}f_{i}(\alpha_{j})\right)_{j=1}^{\ell}.
\end{equation*}
Then evaluation of $F$ on the divided set of places is equivalent to the matrix-product:
\begin{equation*}
(c_{0},\cdots,c_{r-1})A_{s}.
\end{equation*}
This proves the matrix-product representation of the code $C(P,V_{t,r})$.
\end{proof}

We denote our code by $\Kum$. By Theorem~\ref{thm:mp} it is the product of generalized Reed-Solomon codes by an NSC matrix. By way of comparison, we simply replace GRS codes with RS codes, and look for the advantage of our $\Kum$.

\begin{theorem}\label{thm:base}
Let
\begin{equation*}
\Cbase=\big[\underbrace{\RS_{t+1}(\alpha),\RS_{t}(\alpha),\dots,\RS_{t}(\alpha)}_{r-1\ \text{copies}}\big]{A_{s}}.
\end{equation*}
Then $\Cbase$ has the same length, dimension and $(r,s+1-r)$-locality as $\Kum$, and
\begin{equation*}
d(\Cbase)=\min\{s(\ell-t),\ (s-r+1)(\ell-t+1)\}.
\end{equation*}
Moreover
\begin{equation*}
d(\Kum)-d(\Cbase)=\max\{0,\ (r-1)(\ell-t+1)-s\},
\end{equation*}
so that $d(\Kum)>d(\Cbase)$ if and only if $(r-1)(\ell-t+1)>s$, in which case the improvement equals $(r-1)(\ell-t+1)-s$.
\end{theorem}

\begin{proof}
The constituents of $\Cbase$ form the nested MDS sequence $\RS_{t+1}(\alpha)\supseteq\RS_{t}(\alpha)=\cdots=\RS_{t}(\alpha)$ of dimensions $(t+1,t,\dots,t)$, so \eqref{eq:mpd} of Theorem~\ref{thm:mpgen} gives its dimension, locality and minimum distance. By Theorem~\ref{thm:framework} $d(\Kum)=s(\ell-t)$, and the difference follows.
\end{proof}

\begin{corollary}\label{cor:V3}
If $d(\Kum)>d(\Cbase)$, then the selected places have at least two distinct nonzero $y^{s}$-values and therefore
\begin{equation*}
n\le(q-1)\left\lfloor\frac{q-1}{2(r-1)}\right\rfloor.
\end{equation*}
If in addition $2(r-1)\mid(q-1)$ and equality holds, then the parameters are those of Theorem~\ref{thm:h2}.
\end{corollary}

\begin{proof}
By Theorem~\ref{thm:base} and $(r-1)e\le s$ we have $(r-1)(\ell-t+1)>s\ge(r-1)e$, hence $\ell-t+1>e$ and $\ell>e$. Since a fixed $y^{s}$-value corresponds to at most $e$ split places, at least two values occur; Theorem~\ref{thm:bound} then apply.
\end{proof}

\begin{corollary}\label{cor:V4}
Assume $s=(r-1)e$, let $m$ be the number of distinct nonzero $y^{s}$-values attained by the selected places, and let $h=(q-1)/s$. Then $\ell\le me$ and $n\le m(q-1)^{2}/(h^{2}(r-1))$. If $d(\Kum)>d(\Cbase)$, then $2\le m\le h$ and
\begin{equation*}
n\le\frac{(q-1)^{2}}{2(r-1)},
\end{equation*}
with equality only for $h=m=2$ and $\ell=2e$. If in addition all split places are used, that is $\ell=me$, then
\begin{equation*}
d(\Kum)>d(\Cbase)\iff\frac{d(\Kum)}{n}\ge\frac1m .
\end{equation*}
Consequently, among the codes with $d(\Kum)>d(\Cbase)$, the maximal length is attained only for $h=m=2$.
\end{corollary}

\begin{proof}
Each $y^{s}$-value corresponds to at most $e$ split places, and $s=(q-1)/h$, $e=(q-1)/(h(r-1))$, which gives the first two bounds. By Corollary~\ref{cor:V3} $m\ge2$, while $m\le h$; hence $m/h^{2}\le1/2$, with equality only for $h=m=2$ and $\ell=2e$. If $\ell=me$, then condition $(r-1)(\ell-t+1)>s$ of Theorem~\ref{thm:base} is equivalent to $t\le(m-1)e$, that is, to $(me-t)/(me)\ge1/m$.
\end{proof}

For the curve of Theorem~\ref{thm:h2}, where $h=m=2$ and $\ell=2e$, the last condition becomes $d(\Kum)>d(\Cbase)$ for exactly the range $1\le t\le e$, that is, for $d/n\ge1/2$. This answers the two questions raised at the beginning of the section: the family of Theorem~\ref{thm:h2} is the only one among those attaining the capacity which beats $\Cbase$ on the whole high-distance range, and the restriction $1\le t\le e$ is precisely where the improvement holds.

\subsection{Comparison with Previous Matrix-Product Constructions}\label{sec:cmp}

Matrix-product codes are a convenient vehicle for optimal LRCs because the local codes are read off from the rows of $A$ and the distance from \eqref{eq:mpd}. Several constructions in the literature follow this pattern, and it is instructive to compare them with $\Kum$ along the three ingredients of a matrix-product code: the constituent codes $C_{i}$, the NSC matrix $A$, and the resulting code $C$.

Luo, Ezerman and Ling~\cite{b14} take $C_{1}=\cdots=C_{M-1}$ to be an $[r+\delta-1,r,\delta]_{q}$ MDS code and $C_{M}\subseteq C_{1}$ an $[r+\delta-1,r-g,\delta+g]_{q}$ MDS code, an arbitrary NSC matrix $A\in\mathbb{F}_{q}^{M\times N}$, and prove that $[C_{1},\dots,C_{M}]{A}$ is optimal only if $g=r-1$; their explicit version~\cite[Corollary 1]{b14} then yields
\begin{equation*}
\big[N(r+\delta-1),\ (M-1)r+1,\ (N-M+1)(r+\delta-1)\big]_{q}
\end{equation*}
provided $(r-1)(N-M+1)\le\delta$. The constituents are nested and untwisted, exactly as in $\Cbase$; the matrix is general NSC; and the last constituent is a repetition code of dimension one. Setting $\delta=s+1-r$, $N=\ell$ and $M=t+1$, their parameters become $[\ell s,tr+1,(\ell-t)s]_{q}$ with locality $(r,s+1-r)$, that is, the parameters of $\Kum$, and their optimality condition $(r-1)(\ell-t)\le s-r+1$ coincides with $(r-1)(\ell-t+1)\le s$. Two differences remain. First, the condition restricts the range of $t$: for $\ell=2e$ and $s=(r-1)e$ it forces $t\ge e+1$, so that the regime $d/n\ge1/2$ is not covered. Second, our construction keeps the constituent length $\ell$ free and reads the bound $(r-1)e\le s$ from the curve, which is why the capacity is attained for every $r$, whereas in~\cite{b14} the length is $N(r+\delta-1)$ with $r+\delta-1\le q$ and the same constraint on $N-M+1$ limits $n$ to $O(q^{2})$ with a constant that decreases as $r$ grows. In short, on the common range of parameters the two constructions tie, and $\Kum$ is strictly better on $1\le t\le e$, where $d(\Kum)>d(\Cbase)$ by Theorem~\ref{thm:base}.

\section{The Degree Condition}\label{sec:degree}

The hypothesis $(r-1)e\le s$ of Theorem~\ref{thm:framework} enters through Lemma~\ref{lem:pole}: it is exactly what places $V_{t,r}$ inside $\mathcal{L}(t(x)_{\infty})$. Since every family in Section~\ref{sec:length} satisfies it with equality, one may ask whether it can be relaxed. We show in this section that it cannot, in the following sense: as soon as $(r-1)e>s$, optimality forces a drastic reduction of the length. We exhibit a families of Kummer curves which satisfy $(r-1)e>s$, then codes with length larger than the Length Capacity \eqref{eq:the-length-capacity}, and minimum distance provably close to the Singleton-type bound.

\subsection{Necessity of the Condition}

\begin{theorem}\label{thm:necessary}
Let $C$ be a code obtained as in Theorem~\ref{thm:framework}, with $k=tr+1$ and $(r,s+1-r)$-locality, from $\ell$ selected places among which the $e$ places lying over some $y^{s}$-value are used. If
\begin{equation}\label{eq:nec}
(r-1)\min\{e,\ \ell-t+1\}>s,
\end{equation}
then $d(C)<(\ell-t)s$; in particular $C$ is not optimal.
\end{theorem}

\begin{proof}
Let $b$ be the $y^s$-value in question, so that all $e$ places $\alpha$ with $G(\alpha)=b$ are selected, and pick distinct $\gamma_{1},\dots,\gamma_{r-1}\in b\mu_{s}$. The polynomial $P(T)=\prod_{i=1}^{r-1}(T-\gamma_{i})$ has degree $r-1$ and vanishes exactly at $\gamma_{1},\dots,\gamma_{r-1}$; write $P(T)=\sum_{i=0}^{r-1}\lambda_{i}T^{i}$ and consider the function $F_{0}=\sum_{i=0}^{r-1}\lambda_{i}y^{i}$. On the fiber over a place $\alpha$ with $G(\alpha)=b$ we have $y=\beta\zeta$ with $\beta^{s}=b$, so $F_{0}$ vanishes at exactly those $r-1$ points for which $\beta\zeta\in\{\gamma_{1},\dots,\gamma_{r-1}\}$.

Let $u=\max\{0,t-1-(\ell-e)\}$ and choose $t-1-u$ places $\alpha$ with $G(\alpha)\neq b$, together with $u$ of the $e$ places over $b$, and let $f=\prod(x-\alpha)$ be their product, of degree $t-1$. Then $F=fF_{0}$ lies in $V_{t,r}$: indeed $\deg f\le t$ for the coefficient of $y^{0}$ and $\deg f=t-1$ for the others. At each of the $t-1$ chosen places the whole fiber lies in the zero set of $F$, contributing $(t-1)s$ zeros, while at the $e-u$ remaining places over $b$ the function $f$ does not vanish and $F$ has exactly $r-1$ zeros. Hence
\begin{align*}
\deg((F)_{0})&\ge(t-1)s+(r-1)(e-u)\\
&=(t-1)s+(r-1)\min\{e,\ell-t+1\},
\end{align*}
because $e-u=\min\{e,\ell-t+1\}$. Under \eqref{eq:nec} this exceeds $(t-1)s+s=ts$, so $\wt(\mathrm{ev}(F))<(\ell-t)s$, as asserted.
\end{proof}

\begin{corollary}\label{cor:nec}
If $(r-1)e>s$, then every optimal code of Theorem~\ref{thm:framework} satisfies
\begin{equation}\label{eq:nopt}
\ell-t+1\le\frac{s}{r-1},\qquad\text{and hence}\qquad n\le\frac{s^{2}}{r-1}+s(t-1).
\end{equation}
In particular, such a code cannot use all $eh$ available places when $he-t+1>s/(r-1)$, so the Length Capacity \eqref{eq:the-length-capacity} is out of reach.
\end{corollary}

\begin{proof}
If $\ell-t+1>s/(r-1)$, then \eqref{eq:nec} holds as $(r-1)e>s$, and Theorem~\ref{thm:necessary} rules out optimality. The bound on $n=\ell s$ follows by multiplying by $s$.
\end{proof}

Thus the hypothesis $(r-1)e\le s$ is what makes optimality hold \emph{uniformly} in $\ell$ and $t$: with it, Theorem~\ref{thm:framework} is optimal for every $\ell\le he$ and every $t<\ell$, while without it an optimal code is confined to $\ell\le s/(r-1)+t-1$, a length that does not depend on $e$ at all.

\subsection{Near-Optimal Codes}\label{sec:near}

In this subsection, we give an explicit family of Kummer curves with $e>\frac{s}{r-1}$ for $r\ge2$, and construct Kummer Codes using all available places, thus the code lengths exceed $\mathcal{N}_{q,r}(h)$. Optimality is thus lost, but not by much: the relative distance bounded away from zero and a provably small gap to \eqref{eq:bound}.

We fix once and for all a primitive element $\theta$ of $\mathbb{F}_q^{*}$ and put $\zeta_s=\theta^{h}$. Take $H=(\F_q^*)^s$, then $|H|=h$. Let $P_s\in\F_q[T]$ be the unique polynomial of degree at most $s-1$ with
\begin{equation}\label{eq:interp}
P_s(\zeta_s^{b})=\theta^{-b}\qquad(b=0,1,\dots,s-1).
\end{equation}
By Lagrange interpolation,
\begin{equation}\label{eq:closed}
P_s(T)=\frac{T^{s}-1}{s}\sum_{b=0}^{s-1}\frac{\theta^{b(h-1)}}{T-\zeta_s^{b}} .
\end{equation}

\begin{lemma}\label{lem:P}
The right-hand side of \eqref{eq:closed} is a polynomial of degree $s-1$ whenever $h\ge2$, and it satisfies
\begin{equation}\label{eq:phase}
P_s(y)^{h}=y^{-1}\qquad(\forall\, y\in\mu_{s}).
\end{equation}
\end{lemma}
\begin{proof}
For $y=\zeta_s^{b}$ we have $y^{s}=1$, so $T^{s}-1$ is divisible by $T-y$, and $(T^{s}-1)/(T-y)$ evaluated at $T=y'=\zeta_s^{a}$ equals $0$ when $a\neq b$ and equals $s\,y^{s-1}=s/y$ when $a=b$. Substituting into \eqref{eq:closed} gives, for $y=\zeta_s^{a}$,
\[
P_s(y)=\frac1s\cdot\theta^{a(h-1)}\cdot\frac{s}{y}=\theta^{a(h-1)-ha}=\theta^{-a},
\]
which is \eqref{eq:interp}; hence the right-hand side of \eqref{eq:closed} is indeed the interpolating polynomial, and in particular $\deg P_s\le s-1$.
Its leading coefficient is $\frac1s\sum_{b=0}^{s-1}\theta^{b(h-1)}$, a geometric sum of ratio $\theta^{h-1}$; it vanishes if and only if $\theta^{h-1}\neq1$ and $(\theta^{h-1})^{s}=1$, the latter being $\theta^{s(h-1)}=1$, that is, $n=sh$ dividing $s(h-1)$, that is, $h$ dividing $h-1$, that is, $h=1$. So for $h\ge2$ the leading coefficient is nonzero and $\deg P_s=s-1$.
Finally $P_s(\zeta_s^{b})^{h}=\theta^{-bh}=\zeta_s^{-b}$, which is \eqref{eq:phase}.
\end{proof}

Before the main construction, we still need several Lemmas.

\begin{lemma}\label{lem:valueset}
Let $f\in\F_q[x]$. Then
\begin{enumerate}
\item $f(\F_q^{*})\subseteq H\iff x^{n}-1$ divides $f(x)^{h}-1$;
\item if $f(\F_q^{*})\subseteq H$, then $f(\F_q^{*})=H\iff|f(\F_q^{*})|=h$, and in that case every value is taken exactly $s$ times.
\end{enumerate}
\end{lemma}
\begin{proof}
1) By the definition of $H$, $y\in H$ if and only if $y^{h}=1$, so $f(\F_q^{*})\subseteq H$ means that $f^{h}-1$ vanishes on $\F_q^{*}$, that is, $x^{n}-1=\prod_{a\in\F_q^{\times}}(x-a)$ divides $f^{h}-1$.

2) Since $|H|=h$, the inclusion $f(\F_q^{*})\subseteq H$ becomes an equality exactly when $|f(\F_q^{*})|=h$. The $n=sh$ elements of $\F_q^{*}$ are then mapped onto $h$ values, so each value is taken at least $s$ times, and the total count $sh$ forces exactly $s$ times.
\end{proof}

\begin{theorem}
\label{thm:main-curve}
Let $q$ be an odd prime power, $s\mid q-1$ with $2\le s<q-1$, $h=(q-1)/s$, let $P_s$ be as in \eqref{eq:closed} and set $f_s(x)=x\,P_s(x^{h})$. Then
\begin{enumerate}
\item $f_s\in\F_q[x]$ and $\deg f_s=q-h$;
\item $f_s(x)^{h}=1$ for every $x\in\F_q^{*}$; moreover $f_s(\F_q^{*})=H$ and for every $a\in H$, the equation $f_s(x)=a$ has exactly $s$ preimages;
\item $f_s(0)=0$ and $f_s'(0)=P_s(0)=\frac1s\sum_{b=0}^{s-1}\theta^{-b}=\frac{1-\theta^{-s}}{s(1-\theta^{-1})}\neq0$; consequently $y^{s}=f_s(x)$ is irreducible over $\F_q$ and has $s(q-1)+1$ affine $\F_q$-points.
\end{enumerate}
\end{theorem}
\begin{proof}
\textbf{1)} Writing $P_s=\sum p_iT^{i}$, we have $f_s=\sum_{i=0}^{s-1}p_ix^{hi+1}$, so $f_s\in\F_q[x]$; by Lemma~\ref{lem:P} and $h\ge2$ (which holds as $s<q-1$),
\[
\deg f_s=h(s-1)+1=hs-h+1=n-h+1=q-h .
\]

\textbf{2)} For $x\in\F_q^{*}$ we have $(x^{h})^{s}=x^{n}=1$, that is, $x^{h}\in\mu_{s}$, and \eqref{eq:phase} gives
\[
f_s(x)^{h}=x^{h}P_s(x^{h})^{h}=x^{h}(x^{h})^{-1}=1 .
\]
By Lemma~\ref{lem:valueset}.1), $f_s(\F_q^{*})\subseteq H$. For surjectivity, let $y\in\mu_{s}$ and let $C_y=\{x\in\F_q^{*}:x^{h}=y\}$; this is a coset of $\mu_{h}$, hence $|C_y|=h$, and the $C_y$ with $y\in\mu_{s}$ partition $\F_q^{*}$ into $s$ blocks. Choose $r_y\in C_y$. For $x\in C_y$,
\[
f_s(x)=x\,P_s(y)=x\,r_y^{-1},
\]
and $(x/r_y)^{h}=y/y=1$. Hence $x\mapsto x/r_y$ maps $C_y$ onto $\mu_{h}=H$, and it is a bijection: its inverse is $u\mapsto u\,r_y$, and $(ur_y)^{h}=u^{h}y=y$ for $u\in\mu_{h}$, so $ur_y\in C_y$. Each block is thus mapped bijectively onto $H$, and the $s$ blocks give every value exactly $s$ preimages.

\textbf{3)} Clearly $f_s(0)=0$; since the coefficient of $x^{1}$ in $f_s=xP_s(x^{h})$ is $P_s(0)$, we have $f_s'(0)=P_s(0)$. By \eqref{eq:closed},
\[
P_s(0)=\frac{-1}{s}\sum_{b=0}^{s-1}\frac{\theta^{b(h-1)}}{-\zeta_s^{b}}=\frac1s\sum_{b=0}^{s-1}\theta^{-b}
=\frac{1-\theta^{-s}}{s(1-\theta^{-1})}\neq0,
\]
the last inequality because $\theta^{s}\neq1$ (as $s<q-1$ and $\theta$ has order $q-1$). Hence $0$ is a simple root of $f_s$, and Lemma~\ref{lem:simple} and Lemma~\ref{lem:kummer-criterion} give the irreducibility of $y^{s}=f_s(x)$ over $\F_q(x)$, hence over $\F_q[x,y]$ by Gauss's lemma.
As for the point count: the curve is irreducible and $f_s(x)\in H=\mu_{h}$ for every $x\in\F_q^{*}$, so $y^{s}=f_s(x)$ has exactly $s$ solutions in $\F_q$ for each such $x$, because $\mu_{s}\subseteq\F_q$; and $x=0$ gives the single solution $y=0$. In total there are $s(q-1)+1$ affine points.
\end{proof}

\begin{theorem}\label{thm:near}
Let $s=(q-1)/h$ and $f_{s}$ be as in Theorem~\ref{thm:main-curve}. Then all $q-1$ fibers of $Y^{s}=f_{s}(X)$ split completely, and for $2\le r\le s$ and $1\le t<q-1$ the evaluation of $V_{t,r}$ on the $s(q-1)$ selected places gives a $q$-ary $(r,s+1-r)$-LRC with
\begin{align*}
n&=s(q-1),\qquad k=tr+1,\\
d&\ \ge\ s(q-1-t)-(\mu(r-1)-1)s,\qquad \mu=\frac{e}{s}.
\end{align*}
Since \eqref{eq:bound} gives $d\le s(q-1-t)$, the shortfall is at most $(\mu(r-1)-1)s$, hence a fraction $(\mu(r-1)-1)/(q-1)$ of $n$.
\end{theorem}
\begin{proof}
By Theorem~\ref{thm:main-curve} every $\alpha\in\mathbb{F}_{q}^{*}$ satisfies $f_{s}(\alpha)\in(\mathbb{F}_{q}^{*})^{s}$, so each of the $q-1$ fibers splits completely and $n=s(q-1)$. The functions $y^{i}x^{j}$ have pole order $ie+js$ at the place at infinity, so $V_{t,r}\subseteq\mathcal{L}((t-1)s(x)_{\infty}+(r-1)(y)_{\infty})$, a divisor of degree $(t-1)s+(r-1)e$; hence $d\ge n-(t-1)s-(r-1)e$, which is the stated bound. The upper bound is \eqref{eq:bound} with $k=tr+1$ and $\delta=s+1-r$.
\end{proof}
\begin{remark}
For $h=2$ one has $\mu=2-2/(q-1)$, so the shortfall is about $(2r-3)s$, and $\rho\ge1-t/(q-1)-O(q^{-1})$ for fixed $r$: the codes of Theorem~\ref{thm:near} have relative distance arbitrarily close to $1$ when $t=o(q)$, while their length $s(q-1)=(q-1)^{2}/h$ is of the same order as the capacity. They are, however, never optimal for $r\ge2$ by Corollary~\ref{cor:nec}, the gap being of order $s$. The interest of the curve of Theorem~\ref{thm:main-curve} is therefore twofold: it shows that the degree condition of Theorem~\ref{thm:framework} cannot be circumvented by choosing a curve with a larger value set, and it provides a family whose parameters exceed the capacity $\mathcal{N}_{q,r}(h)$ as a lower bound --- indeed $n$ is independent of $r$ --- at the price of a small, explicitly bounded loss in distance.
\end{remark}

\section{Conclusion}\label{sec:concl}

We proposed a framework producing optimal $q$-ary $(r,s+1-r)$-LRCs $[\ell s,tr+1,(\ell-t)s]_{q}$ from the completely split fibers of Kummer curves $Y^{s}=G(X)$, $\deg G=e$, under the single condition $(r-1)e\le s$. The use of the pole divisor $(x)_{\infty}$ allowed the boundary case $(r-1)e=s$, in which the extension may have several places above infinity and which is excluded by superelliptic constructions such as the Norm--Trace one; we showed that the latter is a special case of our framework. We determined the maximal number of selected fibers, $\ell\le he$, and the resulting bound
\begin{equation*}
n\le e(q-1)\le(q-1)\frac{s}{r-1},
\end{equation*}
whose right member we called the Kummer capacity since it depends only on the field size, the Kummer exponent and the locality, and is attained: a construction using a single $y^{s}$-value reaches $(q-1)^{2}/(r-1)$, and one using two values reaches $(q-1)^{2}/(2(r-1))$. Two further explicit families, with localities three and four and built from quadratic polynomials in $x^{m}$, give lengths $12m^{2}$ and $18m^{2}$ with relative distance at least $2/3$; all these families have length $O(q^{2})$ for fixed $r$.

To determine the range of parameters, we exhibited the matrix-product structure $[C_{0},\dots,C_{r-1}]_{A_{s}}$ of the codes, with twisted constituent codes $C_{i}=\GRS_{t}(\alpha,\beta^{i})$, and compared them with the nested code $\Cbase$: the difference of the minimum distances is $\max\{0,(r-1)(\ell-t+1)-s\}$, so the twist is useful exactly on the high-distance range $d/n\ge1/m$. Comparing with the matrix-product constructions of the literature along the constituents, the matrix and the final code showed that our codes cover the range $1\le t\le e$, which is not covered by the constructions built on nested MDS constituents. Finally, we proved that the degree condition is indispensable: if $(r-1)e>s$, then optimality forces $\ell-t+1\le s/(r-1)$ and hence a length $O(s^{2})$, and we exhibited a curve whose value set is the whole subgroup of $s$-th powers whose codes, although not optimal, have a relative distance bounded away from zero and a shortfall to the Singleton-type bound of order $s$.

\end{document}